\documentclass[preprint,3p,authoryear]{elsarticle}
\usepackage[utf8]{inputenc}
\usepackage[english]{babel}
\usepackage{amsmath,amssymb}
\usepackage{booktabs}
\usepackage{enumitem}
\usepackage{float}
\usepackage{graphicx}
\usepackage{eurosym}
\usepackage{bm}
\usepackage{color}
\usepackage[hidelinks]{hyperref}
\usepackage{array}
\newcommand{\ok}{\checkmark}
\journal{arXiv (eess.SY)}

\begin{document}
\begin{frontmatter}

\title{Seven independent reproductions of a market-based bilevel transmission expansion planning model: what the paper does not say}
%% Alternativa: "A many-team reproducibility study of the bilevel transmission expansion planning model of Garcés et al. (2009)"

\author[ua]{Paulo M. De Oliveira-De Jesus\corref{cor}}
\ead{pm.deoliveiradejes@uniandes.edu.co}
\cortext[cor]{Corresponding author.}
\author[ua]{Alejandro Ariza Rodr\'iguez}
\author[ua]{Tom\'as Castro Roa}
\author[ua]{Jacobo David Cer\'on}
\author[ua]{Carlos Fernando D\'iaz Vargas}
\author[ua]{Jonathan David Gonz\'alez}
\author[ua]{Daniel Gerardo Mart\'inez Rojas}
\author[ua]{Andr\'es M\'endez}
\author[ua]{Juan David Roa Ballen}
\author[ua]{Jaime Rueda}
\author[ua]{Juan Diego Sierra Garc\'ia}
\author[ua]{Fabio Andr\'es Silva Galvis}
\author[ua]{Juan Sebasti\'an Torres Soler}
\author[ua]{Luis Daniel Vega Moreno}
\author[ua]{William David Vel\'asquez Bar\'on}
\address[ua]{Department of Electrical and Electronic Engineering, Universidad de los Andes, Bogot\'a, Colombia}

\begin{abstract}
Seven teams independently implemented the market-based bilevel transmission expansion planning model of \citet{garces2009bilevel} and attempted to reproduce its results on Garver's 6-bus system and the IEEE RTS-24. The teams worked from the same statement and sources but chose their own tools and solvers, and every code was re-executed independently: all seven ran and returned exactly the results their teams reported. The bilevel expansion plans of the paper were reproduced by all seven teams in Garver's system and by six of seven in the most demanding case, the RTS-24 with 22 scenarios and contingencies. Behind this agreement, several details that the paper does not state determine whether the published numbers are recovered: offer and bid blocks printed with rounding shift the expected welfare by 0.19~M\euro/year; scenario weights printed as 0.0357 sum to 0.9997, and the two rounding effects nearly cancel, so the literal data reproduce the published welfare for the wrong reasons; a big-$M$ constant in the wrong units silently changes the optimal plan; cost-minimization plans have alternative optima of equal cost but very different welfare; and the welfare reported for those plans comes from a degenerate dispatch that no team could reproduce. Because the objectives of both levels are aligned, the single-level equivalent of the bilevel model reproduced every plan much faster and served as a certificate for the MPEC. We quantify each issue and propose a checklist for authors and reviewers of bilevel planning studies. The codes of the five teams whose members co-author this paper are openly available; the other two teams are reported anonymously.
\end{abstract}

\end{frontmatter}

%%=====================================================================
\section{Introduction}
%%=====================================================================
Optimization models for power system planning are increasingly reported together with their code and data, yet most published results are still reproduced, if at all, by a single team. Many-analysts studies, in which several independent teams address the same question with the same information, reveal how much of a result depends on choices that the original publication does not document. In psychology, 29 teams analysing the same data set reached different conclusions~\citep{silberzahn2018many}, and in neuroimaging no two of 70 teams chose identical analysis workflows~\citep{botvinikNezer2020variability}. Energy research has been urged to open its models and data for the same reasons~\citep{pfenninger2017importance,pfenninger2018opening}, and repeatable analysis has long been advocated for energy optimization models~\citep{decarolis2012case}. In the electricity sector, community benchmarking efforts compare different capacity expansion models on common test cases and show that they yield different results because of both parametric and structural differences~\citep{henry2021promoting}. These efforts compare different models; studies in which several independent teams implement the \emph{same} published power system optimization model, from the same paper, remain rare.

This paper reports such a study for the bilevel transmission expansion planning (TEP) model of \citet{garces2009bilevel}, a widely cited reference for planning within a market environment. Seven teams of students in a graduate-level course on power system planning at Universidad de los Andes received the same statement: implement the model and reproduce its results for Garver's 6-bus system~\citep{garver1970transmission} and the IEEE RTS-24~\citep{grigg1999ieee}. The teams worked independently, chose their own tools, and delivered code, results and reports; every code was then re-executed by the first author, who was the course instructor. Members of five of the seven teams are co-authors of this paper.

The contributions are: (i) a systematic comparison of seven independent implementations against the published Tables IV, V, VIII, IX and X of~\citet{garces2009bilevel}; (ii) the identification and quantification of five details that are absent from or ambiguous in the paper and that change the published numbers; and (iii) a checklist for authors and reviewers of bilevel planning studies. The teams are identified by letters A to G assigned for this paper and are not ranked; the purpose is to understand the sources of discrepancy, not to grade the teams.

%%=====================================================================
\section{The reference model}\label{sec:model}
%%=====================================================================
The model has two levels. The upper level is the transmission planner, who decides which candidate lines to build, $\bm{x}\in\{0,1\}^{n}$; the lower level is the market operator, who clears the market for each scenario $w$ on the network defined by $\bm{x}$:
\begin{align}
\max_{\bm{x}}\quad & \sigma\sum_{w}\delta(w)\,SW_w(\bm{x})-a\sum_k c_kx_k \qquad\text{s.t.}\quad \sum_k c_kx_k\le c^{\max}, \nonumber\\
& SW_w(\bm{x})=\max_{\bm{d},\bm{g},\bm{r},\bm{f},\bm{\theta}}\ \big[B(\bm{d})-C(\bm{g})-U(\bm{r})\big]\quad\text{s.t. Kirchhoff's laws and capacities,} \label{eq:compact}
\end{align}
where:
\begin{itemize}[leftmargin=*,itemsep=1pt,topsep=2pt]
\item $x_k\in\{0,1\}$ is the decision to build candidate circuit $k$ (a line or, in the RTS-24, a 230/138~kV transformer), $n$ is the number of candidate circuits, $c_k$ its investment cost (M\euro), $a=0.10$ the annualization factor applied to the investment, and $c^{\max}$ the investment budget (30~M\euro{} in Garver's system and 23 or 30~M\euro{} in the RTS-24);
\item $w$ indexes the scenarios of demand growth and, in Tables V and X, line outages; $\delta(w)$ is the weight of scenario $w$ (the weights add up to one), and $\sigma=8760$~h/year converts the hourly welfare into annual welfare;
\item $SW_w(\bm{x})$ is the hourly social welfare of the market cleared in scenario $w$ on the network defined by $\bm{x}$;
\item $\bm{g}$ are the accepted generation offer blocks (MW), $\bm{d}$ the accepted demand bid blocks (MW), $\bm{r}$ the load shed at each demand bus (MW), $\bm{f}$ the power flows in the existing and built circuits (MW) and $\bm{\theta}$ the bus voltage angles (rad);
\item $B(\bm{d})=\sum\lambda^D d$ is the declared value of the accepted demand, $C(\bm{g})=\sum\lambda^G g$ the declared cost of the accepted generation, with $\lambda^D$ and $\lambda^G$ the bid and offer prices (\euro/MWh), and $U(\bm{r})=\sum c^U r$ the cost of load shedding, priced at $c^U$ equal to 100 times the bid price of the first (highest-priced) block of each demand;
\item ``Kirchhoff's laws and capacities'' stands for the nodal power balances, the DC flow equations of the existing and built circuits ($f_k=b_k(\theta_{o(k)}-\theta_{r(k)})$ with susceptance $b_k$), the flow limits, the limits of every offer and bid block, a minimum consumption of 90\% of the total bid of each demand, and the angle limits.
\end{itemize}
The complete formulation, with its numbering, is given in~\citet[eqs.~(1)--(45)]{garces2009bilevel}. Each lower level is a linear program, so it can be replaced by its primal and dual constraints and a strong-duality equality; bilinear terms are linearized with big-$M$ constants $M$ (angles) and $\Gamma$ (duals), which yields a MILP. We call it the MPEC formulation. Because the objective of the planner is a non-negative combination of the lower-level objectives, the problem can also be solved as a single-level (SL) problem without dual variables~\citep[Sec.~II-B]{garces2009bilevel}.

The paper also reports, for each demand scenario, a cost-minimization plan whose upper-level objective is the investment plus the cost of load shedding. These plans are then evaluated with the welfare of the market, which leads to the ``Social welfare'' and ``Average social welfare'' columns of Tables IV and VIII of~\citet{garces2009bilevel}.

%%=====================================================================
\section{Study design}\label{sec:design}
%%=====================================================================
\paragraph{Statement} All teams received the same project statement, the paper~\citep{garces2009bilevel} and the doctoral thesis on which it is based~\citep{garces2010tesis}. They were asked to reproduce Tables IV and V (Garver's system: three demand scenarios, and single contingencies), Table VIII (RTS-24: three demand scenarios) and Table X (RTS-24: the 22 scenarios with demand growth and contingencies of Table IX).

\paragraph{Teams and tools} Seven teams of two or three students took part. Table~\ref{tab:teams} lists their modelling tools and solvers; no tool was prescribed.

\paragraph{Use of generative AI} The course allowed generative AI assistants, provided that their use was declared. Six teams declared it: three named the same assistant (Claude, Anthropic), three did not name the tool, and one team declared no use (Table~\ref{tab:teams}). A common assistant could reduce the independence of the implementations. The evidence suggests that it did not determine the outcome: the implementations differ in modelling layer, solver and formulation, and the issues of Section~\ref{sec:details} that several teams met were resolved, or not, regardless of the assistant: the exact block proportions were inferred by teams A, B and D, and alternative cost-minimization optima were obtained by teams A, B and F, in both cases by teams with and without a named assistant.

\paragraph{Verification} Every code was re-executed by the first author in November 2026, and the RTS-24 MPEC cases that required a full Gurobi licence were run on a separate machine. A result is counted as reproduced when the expansion plan and the investment coincide with the paper, and the expected welfare differs by at most 0.005~M\euro{} (rounding of the published values).

\begin{table}[H]
\centering
\caption{Tools used by the seven teams, formulation used for Table X (RTS-24 with 22 scenarios) and generative AI assistant declared in the team's report (no team stated the model version). Times measured in the independent re-execution unless stated.}
\label{tab:teams}
\small
\footnotesize\setlength{\tabcolsep}{4pt}
\begin{tabular}{l>{\raggedright\arraybackslash}p{2.6cm}>{\raggedright\arraybackslash}p{1.8cm}>{\raggedright\arraybackslash}p{2.9cm}>{\raggedright\arraybackslash}p{3.4cm}>{\raggedright\arraybackslash}p{1.9cm}}
\toprule
Team & Modelling layer & Solver & Table X formulation & Table X solution time & Generative AI (as declared) \\
\midrule
A & Pyomo (own package) & Gurobi / HiGHS & MPEC and SL & 21.6~min (MPEC, Gurobi); 29~s (SL) & not named \\
B & Custom sparse matrices (SciPy) & HiGHS & MPEC & 164~s & not named \\
C & Custom layer on SciPy & HiGHS & SL only & $\approx$3.5~min & none declared \\
D & gurobipy & Gurobi & MPEC and SL & 34--52~min (MPEC) & Claude (Anthropic) \\
E & Pyomo (own package) & HiGHS & MPEC & -- (different plan) & not named \\
F & Pyomo & HiGHS & SL; MPEC stopped at 5.8\% gap & 6~min (SL); 29~min (MPEC, re-execution) & Claude (Anthropic) \\
G & Pyomo & Gurobi / HiGHS & SL, MPEC with fixed plan as certificate & 2~s (certificate) & Claude (Anthropic) \\
Reference model & -- & CPLEX 11 & MPEC & 5.43~h & -- \\
\bottomrule
\end{tabular}
\end{table}

%%=====================================================================
\section{What is reproduced}\label{sec:results}
%%=====================================================================
\paragraph{Computational reproducibility} All seven codes ran in the independent re-execution and returned the plans and welfare values reported by their teams, with differences only in the last printed digit. This first level of reproducibility, the code reproducing its own report, held for every team.

\begin{figure}[!htb]
\centering
\includegraphics[width=0.72\linewidth]{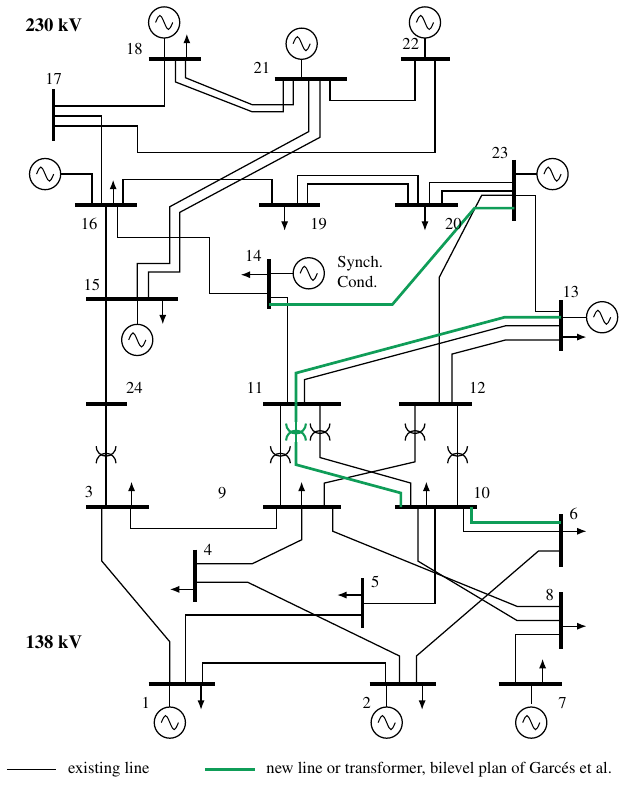}
\caption{Bilevel plan of Table VIII of~\citet{garces2009bilevel} for the IEEE RTS-24 (network adapted from~\citet[Fig.~2]{garces2009bilevel}): new 138~kV line 6-10, new 230/138~kV transformer 10-11, new 230~kV line 11-13 and a 230~kV line in the new corridor 14-23, in green.}
\label{fig:rtsplan}
\end{figure}

\paragraph{Agreement with the paper} Table~\ref{tab:summary} summarizes the outcome; the detailed results are listed in \ref{app:tables}. The bilevel plans, which are the main result of~\citet{garces2009bilevel}, are robust: all seven teams reproduce the plan, investment and expected welfare of Garver's system (Table IV, plan 2-3, 3-5, 4-6 (3), 25.10~M\euro, 292.71~M\euro) and, among the teams that ran it, the six single-contingency cases of Table V. In the RTS-24 all seven teams obtain the published bilevel plan of Table VIII, and six of seven the plan of Table X. The bilevel plan of Table VIII (Fig.~\ref{fig:rtsplan}) includes, in corridor 10-11, a second 230/138~kV transformer, which costs 9.65~M\euro{} and is the most expensive element of the plan; the paper refers to all candidate circuits as lines, and in the DC model a transformer at nominal ratio is indeed a series reactance with its own capacity and cost.

 The welfare values, however, are reproduced exactly only by the teams that resolved the data issues of Section~\ref{sec:details}. The cost-minimization plans of the RTS-24 are unique and were reproduced by all six teams that ran them; in Garver's system, by contrast, they have alternative optima (Section~\ref{sec:altopt}).

\paragraph{Single-level equivalent as a certificate} Since the upper-level objective is a non-negative combination of the lower-level objectives, the bilevel problem can be solved as a single-level problem without dual variables or dual big-$M$ constants~\citep[Sec.~II-B]{garces2009bilevel}. Every team that solved both formulations obtained the same plan with both, and the single-level problem was much faster: 29~s against 21.6~min for Table X in the implementation of team A, and 6~min against 29~min in that of team F. One team (G) solved the single-level problem and then the MPEC with the plan fixed, which certifies optimality in 2~s. In this model, therefore, the single-level equivalent is both the fastest way to obtain the plan and a free check of the MPEC.

\begin{table}[H]
\centering
\caption{Reproduction of the published results. \ok: plan, investment and expected welfare as published; $+0.19$: same plan with an offset of the expected welfare (M\euro/year); alt.: alternative optimal plan of equal cost; n.r.: not run.}
\label{tab:summary}
\small
\footnotesize\setlength{\tabcolsep}{4pt}
\begin{tabular}{lcccccc}
\toprule
Team & IV bilevel & IV cost-min.\ plans & V (6 cases) & VIII bilevel & VIII cost-min.\ plans & X \\
\midrule
A & \ok & alt.\ (E1, E2) & \ok$^\ast$ & \ok & \ok$^\ast$ & \ok \\
B & \ok & alt.\ (E2) & \ok & \ok & \ok & \ok \\
C & \ok & \ok & \ok & $+0.19$ & $+0.18$ & $-0.02$ \\
D & \ok & \ok & \ok & \ok & \ok & \ok \\
E & \ok & \ok & n.r. & $+0.19$ & n.r. & different plan \\
F & \ok & alt.\ (E1) & \ok & $+0.19$ & $+0.18$ & $+0.19$ \\
G & \ok & \ok & \ok & $+0.19$ & $+0.18$ & $+0.19$ \\
\bottomrule
\end{tabular}
\end{table}
\noindent{\small $^\ast$The report omits the number of circuits per corridor in some plans; the code returns the complete plan.}

%%=====================================================================
\section{What the paper does not say}\label{sec:details}
%%=====================================================================

\subsection{Rounded offer and bid blocks}
Table VI of~\citet{garces2009bilevel} lists the offer and bid blocks of the RTS-24 rounded to integers or half-units, e.g., 230, 173, 173~MW for a 576~MW generator. Four teams used the printed values and obtained the published plans with an almost constant offset of $+0.18$ to $+0.19$~M\euro/year in the expected welfare (742.78 instead of 742.59 in Table VIII). Three teams inferred the underlying proportions, 40/30/30\% of the capacity for generation blocks and 80/10/10\% of the demand for bid blocks, and reproduced the published values to the last digit. The offset is small relative to the welfare, but it shows that the published figures were computed with unrounded data that are not given in the paper.

\subsection{Scenario weights that do not add up to one}
Table IX gives the 22 scenarios of the multi-contingency case with weights 0.25 for the base scenario and 0.0357 for each of the other 21, which add up to 0.9997. The value consistent with the paper is $0.75/21=1/28$. Table~\ref{tab:combos} shows the expected welfare of the published plan under the four combinations of printed or exact blocks and weights: only exact blocks with exact weights give the published 717.97~M\euro. The literal data (printed blocks and printed weights) give 717.95, deceptively close to the published value: the two rounding effects, $+0.19$ from the blocks and $-0.21$ from the weights, almost cancel. A team that uses the data as printed therefore obtains an apparently exact reproduction for the wrong reasons.

\begin{table}[H]
\centering
\caption{Expected welfare (M\euro/year) of the published Table X plan for the four combinations of data, as computed by the teams that evaluated them.}
\label{tab:combos}
\small
\begin{tabular}{lcc}
\toprule
 & Printed weights (0.0357) & Exact weights (1/28) \\
\midrule
Printed blocks & 717.95 & 718.16 \\
Exact blocks & 717.76 & \textbf{717.97} \\
\bottomrule
\end{tabular}
\end{table}

\subsection{A big-$M$ constant in the wrong units}
One team set the angle big-$M$ constant to 1000 but applied it to a constraint written in MW rather than in radians. In the base case the constraint is never binding, but under the contingency of line 15-24 it becomes active, forces 63.8~MW of load shedding and leads to a different expansion plan with an expected welfare of 518.77 instead of 717.97~M\euro. The solver reported an optimal solution without any warning. With $M=10^5$ the published value is recovered to within 0.01~M\euro{} (717.98); the remaining difference is due to a transcription error discussed below. This is a practical instance of the warning by \citet{pineda2019solving} that big-$M$ values tuned by trial and error may yield suboptimal solutions. Comparing the MPEC with the single-level equivalent (Section~\ref{sec:results}) would have revealed the problem immediately.

\subsection{Transcription of scenario data}
The 22 scenarios of Table IX are given as demand factors by zone and outaged lines, and each team typed them by hand. The same team applied the factor 1.2 to the south-east zone (buses 2, 6, 7, 8 and 10) in scenario 2, where the table specifies 1.1 for the south-west zone only. Once this was corrected together with the big-$M$ constant, its code returned the published plan with 717.95~M\euro{}, the value of the literal data in Table~\ref{tab:combos}. Data published only as printed tables invite this kind of error, which machine-readable files would avoid.

\subsection{Alternative optima of the cost-minimization plans}\label{sec:altopt}
The cost-minimization plans are designed for one demand scenario and then evaluated in all of them. Their average welfare is often strongly negative ($-2613.02$~M\euro{} for scenario E1 of Garver's system and $-2430.44$~M\euro{} for scenario E1 of the RTS-24) because a plan built for the base demand cannot serve the higher demand of the other scenarios, and the resulting load shedding is priced at 100 times the highest bid. Several teams found these values surprising until they traced them to the shedding price, which the paper states but does not connect to the tables.

\begin{figure}[!htb]
\centering
\begin{minipage}[b]{0.48\linewidth}\centering
\includegraphics[width=\linewidth]{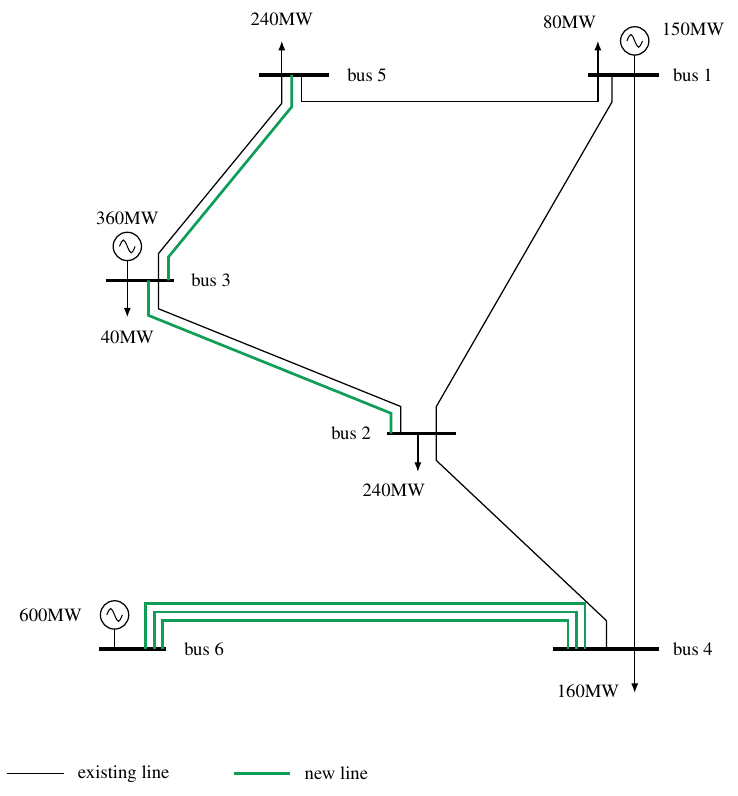}\\
{\footnotesize (a) Published plan: 2-3, 3-5, 4-6 (3); 25.10~M\euro; average welfare 292.71~M\euro}
\end{minipage}\hfill
\begin{minipage}[b]{0.48\linewidth}\centering
\includegraphics[width=\linewidth]{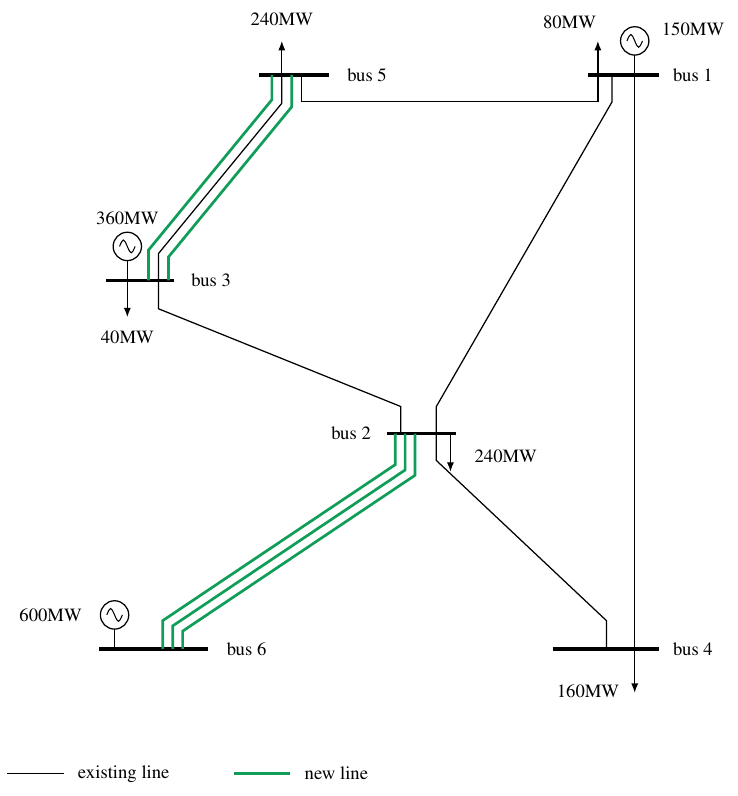}\\
{\footnotesize (b) Alternative optimum: 2-6 (3), 3-5 (2); 25.10~M\euro; average welfare $-556.54$~M\euro}
\end{minipage}
\caption{Two optimal plans of equal cost for the cost-minimization problem of scenario E2 in Garver's system (network adapted from~\citet[Fig.~1]{garces2009bilevel}). New lines in green, parallel to the existing route of their corridor.}
\label{fig:altopt}
\end{figure}

The cost-minimization problems of Garver's system have several optimal plans of equal cost: four in scenario E1 and two in scenario E2. The paper reports one of them without mentioning the others. Three teams obtained an alternative optimum from their solver. The investment is the same, but the average welfare of the alternative plans can be very different: in scenario E2, the published plan 2-3, 3-5, 4-6 (3) gives 292.71~M\euro, whereas the alternative 2-6 (3), 3-5 (2), with the same cost of 25.10~M\euro, gives $-556.54$~M\euro. Figure~\ref{fig:altopt} shows the two plans. The published plan connects the generation of bus 6 to bus 4 and reinforces the paths from bus 3 to buses 2 and 5; the alternative sends all the generation of bus 6 to bus 2 and does not reinforce corridor 2-3. Both meet the demand of scenario E2 at the same cost, but only the first can serve the other two scenarios without load shedding.

\subsection{Welfare of a degenerate dispatch}
The ``Social welfare'' column of the cost-minimization rows (Tables IV and VIII) could not be reproduced by any team. The cost-minimization objective penalizes only investment and load shedding, so the market dispatch of each plan is degenerate: many dispatches attain the same objective, and their welfare varies widely. Table~\ref{tab:degenerate} shows the range of welfare over the optimal dispatches of the published plans, computed by fixing the plan and the optimal value of the cost-minimization objective and minimizing and maximizing the welfare. The published values lie inside these ranges, and the teams that cleared the market for the published plan obtained the upper end of each range. The column therefore depends on the dispatch returned by the solver and should not be used to compare plans.

\begin{figure}[!htb]
\centering
\includegraphics[width=\linewidth]{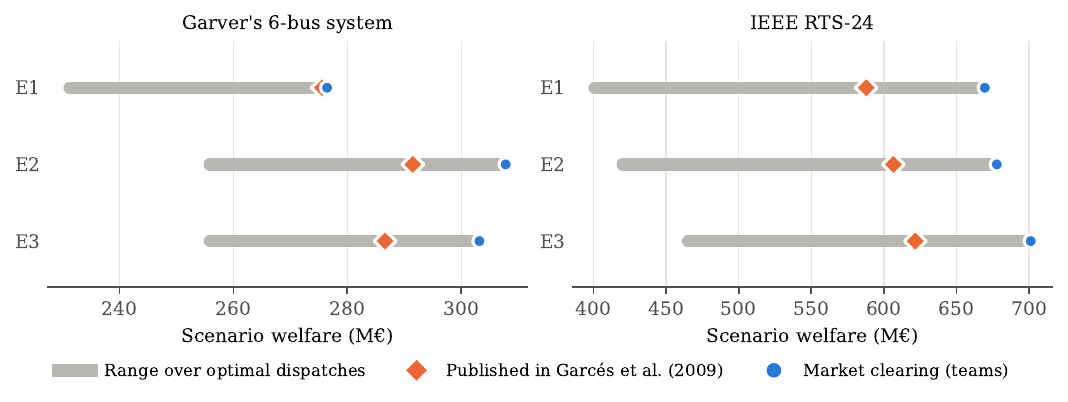}
\caption{Welfare of the cost-minimization plans of~\citet{garces2009bilevel}: range over all optimal dispatches (bar), published value (diamond) and value obtained by clearing the market (circle).}
\label{fig:degenerate}
\end{figure}

\begin{table}[H]
\centering
\caption{Welfare (M\euro) of the cost-minimization plans: published value and range over all optimal dispatches.}
\label{tab:degenerate}
\small
\begin{tabular}{llccc}
\toprule
System & Scenario & Published & Range of optimal dispatches & Market clearing \\
\midrule
Garver & E1 & 275.60 & 231.28 -- 276.45 & 276.45 \\
Garver & E2 & 291.50 & 255.86 -- 307.79 & 307.79 \\
Garver & E3 & 286.62 & 255.90 -- 303.19 & 303.19 \\
RTS-24 & E1 & 587.83 & 400.83 -- 669.51 & 669.51 \\
RTS-24 & E2 & 606.54 & 420.22 -- 677.79 & 677.79 \\
RTS-24 & E3 & 621.62 & 465.20 -- 701.10 & 701.10 \\
\bottomrule
\end{tabular}
\end{table}
The ranges were computed independently with the exact blocks; with the printed blocks every value of the RTS-24 increases by 0.18 to 0.23~M\euro. Figure~\ref{fig:degenerate} displays the same information.

%%=====================================================================
\section{Recommendations}\label{sec:recommendations}
%%=====================================================================
From the five issues above, we suggest the following checklist for authors and reviewers of bilevel planning studies:
\begin{enumerate}
\item Publish the data with the precision used in the computations, or the rule that generates them (e.g., block proportions), together with machine-readable files.
\item Check that scenario weights add up to one, and state them exactly (fractions rather than rounded decimals).
\item Report the big-$M$ constants, their units and how they were chosen; whenever an equivalent formulation without them exists, use it to certify the MPEC solution.
\item Report whether the optimal plan is unique; if it is not, list the alternative optima or the tie-breaking rule.
\item Do not report quantities that depend on a degenerate solution, such as the welfare of a dispatch obtained with a different objective, or report their range.
\item Report the formulation actually solved (MPEC or single level), the solver and the optimality gap.
\end{enumerate}

%%=====================================================================
\section{Conclusions}\label{sec:conclusions}
%%=====================================================================
Seven independent teams implemented the bilevel transmission expansion planning model of \citet{garces2009bilevel} with different tools, and all seven codes reproduced their own reported results on re-execution. The main result of the paper is robust: all teams obtained the bilevel plans of Garver's system, and six of seven the plan of the RTS-24 with 22 scenarios and contingencies, which was computed originally in 5.43~h and was obtained here in between 2~s (as a certificate) and about 50~min.

The published numbers, however, depend on five details that the paper does not state. The offer and bid blocks were rounded in print, which shifts the expected welfare by 0.19~M\euro/year; the scenario weights add up to 0.9997, which shifts it by $-0.21$~M\euro/year; and the two effects nearly cancel, so that the literal data give 717.95 instead of 717.97~M\euro{} and suggest a successful reproduction for the wrong reasons. A big-$M$ constant in the wrong units changed the optimal plan without any warning from the solver. The cost-minimization plans of Garver's system have alternative optima of equal cost whose average welfare differs by up to 849~M\euro, and the scenario welfare reported for those plans belongs to a degenerate dispatch whose value spans tens to hundreds of M\euro, so it could not be reproduced by any team. Except for the big-$M$ error, which affected a single team, each issue was found independently by more than one team, and all were confirmed by re-execution.

Two practical lessons follow. First, whenever the objectives of both levels are aligned, the single-level equivalent should be solved alongside the MPEC: it was faster in every case and would have exposed the big-$M$ error at once. Second, the checklist of Section~\ref{sec:recommendations} (exact or machine-readable data, exact weights, documented big-$M$ constants, reported alternative optima and no values from degenerate solutions) would have prevented every discrepancy documented here. Finally, many-team reproduction proved to be a natural exercise for a graduate course on power system planning: it trains students in careful modelling and, at the same time, produces evidence useful to the research community.

\section*{CRediT authorship contribution statement}
\textbf{P.M. De Oliveira-De Jesus:} conceptualization, methodology, supervision, software (independent verification), validation, formal analysis, writing -- original draft, writing -- review and editing.
\textbf{A. Ariza Rodr\'iguez, T. Castro Roa, J.D. Cer\'on, C.F. D\'iaz Vargas, J.D. Gonz\'alez, D.G. Mart\'inez Rojas, A. M\'endez, J.D. Roa Ballen, J. Rueda, J.D. Sierra Garc\'ia, F.A. Silva Galvis, J.S. Torres Soler, L.D. Vega Moreno, W.D. Vel\'asquez Bar\'on:} software, investigation, validation (independent implementations of teams A, C, D, E and G), writing -- review and editing.

\section*{Acknowledgments}
The authors thank the members of teams B and F, whose independent implementations are analysed in this paper in anonymized form, and all the students of the course IELE4100 Power System Planning (Universidad de los Andes, second semester of 2026).

\section*{Ethics statement}
The study analyses only the technical deliverables (codes, numerical results and reports) of course projects, after grading. All students were informed of the study and invited to take part as co-authors. The members of five teams accepted and authorized the publication of their codes under the MIT licence; the two remaining teams did not take part, are identified only by letters, and their codes are not released. No personal data are reported, and the results of the teams are not ranked.

\section*{Declaration of generative AI use}
During the preparation of this work the first author used Claude (Anthropic) to assist in re-executing and comparing the teams' codes, compiling the comparison tables and drafting the manuscript. Several teams also used generative AI assistants during their projects, as declared in their reports (Table~\ref{tab:teams}). All results were verified by re-execution, and the authors reviewed and edited the content and take full responsibility for the content of the publication.

\section*{Data and code availability}
The source codes, input data and results of teams A, C, D, E and G are openly available in Zenodo at \url{https://doi.org/10.5281/zenodo.25166444} (version 1.0.0) and in GitHub at \url{https://github.com/pmdeoliveiradejesus/reproducibility-garces2009}. The codes of teams B and F are not released. The data needed to reproduce the reference results are also given in the paper: the block proportions (40/30/30\% for offers and 80/10/10\% for bids) and the exact scenario weights ($1/28$) are stated in Section~\ref{sec:details}, and all other data are those of~\citet{garces2009bilevel}. The verified results of all seven teams are listed in \ref{app:tables}.

\bibliographystyle{elsarticle-harv}
\bibliography{reproducibilidad_garces}

\appendix
\section{Detailed comparison tables}\label{app:tables}
The following tables list the results reported by each team, as verified by re-execution. Plans are written as corridors with the number of new circuits in parentheses; the order of the corridors is immaterial.
\begin{table}[H]\centering\scriptsize\setlength{\tabcolsep}{3pt}
\caption{Garver's system, Table IV of~\citep{garces2009bilevel}: plans and average welfare by team.}\label{tab:A4}
\begin{tabular}{ll>{\raggedright\arraybackslash}p{4.2cm}rr}\toprule Approach & Source & Plan & Inv.\ (M\euro) & Avg.\ welfare (M\euro) \\\midrule
Bilevel & Ref. & 3-5, 2-3, 4-6 (3) & 25.10 & 292.71 \\
 & Team A & 2-3, 3-5, 4-6 (3) & 25.10 & 292.71 \\
 & Team B & 2-3, 3-5, 4-6 (3) & 25.10 & 292.71 \\
 & Team C & 2-3, 3-5, 4-6 (3) & 25.10 & 292.71 \\
 & Team D & 2-3, 3-5, 4-6 (3) & 25.10 & 292.71 \\
 & Team E & 2-3, 3-5, 4-6 (3) & 25.10 & 292.71 \\
 & Team F & 2-3, 3-5, 4-6 (3) & 25.10 & 292.71 \\
 & Team G & 2-3, 3-5, 4-6 (3) & 25.10 & 292.71 \\
\midrule
Cost-min.\ E1 & Ref. & 3-5, 2-3, 2-6 (2) & 19.31 & $-$2613.02 \\
 & Team A & 2-3, 3-5, 4-6 (2) & 19.31 & $-$2600.38 \\
 & Team B & 2-3, 2-6 (2), 3-5 & 19.31 & $-$2613.03 \\
 & Team C & 2-3, 3-5, 2-6 (2) & 19.31 & $-$2613.03 \\
 & Team D & 3-5, 2-3, 2-6 (2) & 19.31 & $-$2613.03 \\
 & Team E & 3-5, 2-3, 2-6 (2) & 19.31 & $-$2613.03 \\
 & Team F & 2-3, 3-5, 4-6 (2) & 19.31 & $-$2600.38 \\
 & Team G & 2-3, 2-6 (2), 3-5 & 19.31 & $-$2613.03 \\
\midrule
Cost-min.\ E2 & Ref. & 3-5, 2-3, 4-6 (3) & 25.10 & 292.71 \\
 & Team A & 2-6 (3), 3-5 (2) & 25.10 & $-$556.54 \\
 & Team B & 2-6 (3), 3-5 (2) & 25.10 & $-$556.54 \\
 & Team C & 2-3, 3-5, 4-6 (3) & 25.10 & 292.71 \\
 & Team D & 3-5, 2-3, 4-6 (3) & 25.10 & 292.71 \\
 & Team E & 3-5, 2-3, 4-6 (3) & 25.10 & 292.71 \\
 & Team F & 2-3, 3-5, 4-6 (3) & 25.10 & 292.71 \\
 & Team G & 2-3, 3-5, 4-6 (3) & 25.10 & 292.71 \\
\midrule
Cost-min.\ E3 & Ref. & 3-5, 2-6, 4-6 (2) & 21.24 & $-$423.57 \\
 & Team A & 2-6, 3-5, 4-6 (2) & 21.24 & $-$423.57 \\
 & Team B & 2-6, 3-5, 4-6 (2) & 21.24 & $-$423.57 \\
 & Team C & 3-5, 2-6, 4-6 (2) & 21.24 & $-$423.57 \\
 & Team D & 3-5, 2-6, 4-6 (2) & 21.24 & $-$423.57 \\
 & Team E & 3-5, 2-6, 4-6 (2) & 21.24 & $-$423.57 \\
 & Team F & 2-6, 3-5, 4-6 (2) & 21.24 & $-$423.57 \\
 & Team G & 2-6, 3-5, 4-6 (2) & 21.24 & $-$423.57 \\
\bottomrule\end{tabular}\end{table}
\begin{table}[H]\centering\scriptsize\setlength{\tabcolsep}{3pt}
\caption{Garver's system with single contingencies, Table V of~\citep{garces2009bilevel}.}\label{tab:A5}
\begin{tabular}{ll>{\raggedright\arraybackslash}p{4.2cm}rr}\toprule Outaged line & Source & Plan & Inv.\ (M\euro) & Avg.\ welfare (M\euro) \\\midrule
1-2 & Ref. & 2-3, 3-5, 4-6 (3) & 25.10 & 292.71 \\
 & Team A & 2-3, 3-5, 4-6 & 25.10 & 292.71 \\
 & Team B & 2-3, 3-5, 4-6 (3) & 25.10 & 292.71 \\
 & Team C & 2-3, 3-5, 4-6 (3) & 25.10 & 292.71 \\
 & Team D & 2-3, 3-5, 4-6 (3) & 25.10 & 292.71 \\
 & Team E & n.r. & n.r. & n.r. \\
 & Team F & 2-3, 3-5, 4-6 (3) & 25.10 & 292.71 \\
 & Team G & 2-3, 3-5, 4-6 (3) & 25.10 & 292.71 \\
\midrule
1-4 & Ref. & 2-3, 3-5, 4-6 (3) & 25.10 & 292.71 \\
 & Team A & 2-3, 3-5, 4-6 & 25.10 & 292.71 \\
 & Team B & 2-3, 3-5, 4-6 (3) & 25.10 & 292.71 \\
 & Team C & 2-3, 3-5, 4-6 (3) & 25.10 & 292.71 \\
 & Team D & 2-3, 3-5, 4-6 (3) & 25.10 & 292.71 \\
 & Team E & n.r. & n.r. & n.r. \\
 & Team F & 2-3, 3-5, 4-6 (3) & 25.10 & 292.71 \\
 & Team G & 2-3, 3-5, 4-6 (3) & 25.10 & 292.71 \\
\midrule
1-5 & Ref. & 1-5, 2-3, 3-5, 4-6 (3) & 28.96 & 292.72 \\
 & Team A & 1-5, 2-3, 3-5, 4-6 & 28.96 & 292.72 \\
 & Team B & 1-5, 2-3, 3-5, 4-6 (3) & 28.96 & 292.71 \\
 & Team C & 1-5, 2-3, 3-5, 4-6 (3) & 28.96 & 292.72 \\
 & Team D & 1-5, 2-3, 3-5, 4-6 (3) & 28.96 & 292.72 \\
 & Team E & n.r. & n.r. & n.r. \\
 & Team F & 1-5, 2-3, 3-5, 4-6 (3) & 28.96 & 292.72 \\
 & Team G & 1-5, 2-3, 3-5, 4-6 (3) & 28.96 & 292.72 \\
\midrule
2-3 & Ref. & 2-3, 3-5, 4-6 (3) & 25.10 & 292.53 \\
 & Team A & 2-3, 3-5, 4-6 & 25.10 & 292.53 \\
 & Team B & 2-3, 3-5, 4-6 (3) & 25.10 & 292.53 \\
 & Team C & 2-3, 3-5, 4-6 (3) & 25.10 & 292.53 \\
 & Team D & 2-3, 3-5, 4-6 (3) & 25.10 & 292.53 \\
 & Team E & n.r. & n.r. & n.r. \\
 & Team F & 2-3, 3-5, 4-6 (3) & 25.10 & 292.53 \\
 & Team G & 2-3, 3-5, 4-6 (3) & 25.10 & 292.53 \\
\midrule
2-4 & Ref. & 2-3, 3-5, 4-6 (3) & 25.10 & 292.71 \\
 & Team A & 2-3, 3-5, 4-6 & 25.10 & 292.71 \\
 & Team B & 2-3, 3-5, 4-6 (3) & 25.10 & 292.71 \\
 & Team C & 2-3, 3-5, 4-6 (3) & 25.10 & 292.71 \\
 & Team D & 2-3, 3-5, 4-6 (3) & 25.10 & 292.71 \\
 & Team E & n.r. & n.r. & n.r. \\
 & Team F & 2-3, 3-5, 4-6 (3) & 25.10 & 292.71 \\
 & Team G & 2-3, 3-5, 4-6 (3) & 25.10 & 292.71 \\
\midrule
3-5 & Ref. & 2-3, 3-5 (2), 4-6 (3) & 28.96 & 292.70 \\
 & Team A & 2-3, 3-5 , 4-6 & 28.96 & 292.70 \\
 & Team B & 2-3, 3-5 (2), 4-6 (3) & 28.96 & 292.70 \\
 & Team C & 2-3, 3-5 (2), 4-6 (3) & 28.96 & 292.70 \\
 & Team D & 2-3, 3-5 (2), 4-6 (3) & 28.96 & 292.70 \\
 & Team E & n.r. & n.r. & n.r. \\
 & Team F & 2-3, 3-5 (2), 4-6 (3) & 28.96 & 292.70 \\
 & Team G & 2-3, 3-5 (2), 4-6 (3) & 28.96 & 292.70 \\
\bottomrule\end{tabular}\end{table}
\begin{table}[H]\centering\scriptsize\setlength{\tabcolsep}{3pt}
\caption{IEEE RTS-24 without contingencies, Table VIII of~\citep{garces2009bilevel}.}\label{tab:A8}
\begin{tabular}{ll>{\raggedright\arraybackslash}p{4.2cm}rr}\toprule Approach & Source & Plan & Inv.\ (M\euro) & Avg.\ welfare (M\euro) \\\midrule
Bilevel & Ref. & 6-10, 10-11, 11-13, 14-23 & 22.99 & 742.59 \\
 & Team A & 6-10, 10-11, 11-13, 14-23 & 22.99 & 742.59 \\
 & Team B & 6-10, 10-11, 11-13, 14-23 & 22.99 & 742.59 \\
 & Team C & 6-10, 10-11, 11-13, 14-23 & 22.99 & 742.78 \\
 & Team D & 6-10, 10-11, 11-13, 14-23 & 22.99 & 742.59 \\
 & Team E & 6-10, 10-11, 11-13, 14-23 & 22.99 & 742.78 \\
 & Team F & 6-10, 10-11, 11-13, 14-23 & 22.99 & 742.78 \\
 & Team G & 6-10, 10-11, 11-13, 14-23 & 22.99 & 742.78 \\
\midrule
Cost-min.\ E1 & Ref. & 6-7, 7-8, 13-14 & 9.02 & $-$2430.44 \\
 & Team A & 6-7, 7-8, 13-14 & 9.02 & $-$2430.44 \\
 & Team B & 6-7, 7-8, 13-14 & 9.02 & $-$2430.44 \\
 & Team C & 6-7, 7-8, 13-14 & 9.02 & $-$2430.25 \\
 & Team D & 6-7, 7-8, 13-14 & 9.02 & $-$2430.44 \\
 & Team E & n.r. & n.r. & n.r. \\
 & Team F & 6-7, 7-8, 13-14 & 9.02 & $-$2430.25 \\
 & Team G & 6-7, 7-8, 13-14 & 9.02 & $-$2430.25 \\
\midrule
Cost-min.\ E2 & Ref. & 6-7 (2), 7-8, 2-8, 11-13 & 17.48 & 687.17 \\
 & Team A & 2-8, 6-7, 7-8, 11-13 & 17.48 & 687.17 \\
 & Team B & 6-7 (2), 7-8, 2-8, 11-13 & 17.48 & 687.17 \\
 & Team C & 6-7 (2), 7-8, 2-8, 11-13 & 17.48 & 687.35 \\
 & Team D & 6-7 (2), 7-8, 2-8, 11-13 & 17.48 & 687.17 \\
 & Team E & n.r. & n.r. & n.r. \\
 & Team F & 2-8, 6-7 (2), 7-8, 11-13 & 17.48 & 687.35 \\
 & Team G & 2-8, 6-7 (2), 7-8, 11-13 & 17.48 & 687.35 \\
\midrule
Cost-min.\ E3 & Ref. & 6-10, 7-8 (2), 13-14 & 9.13 & $-$1399.75 \\
 & Team A & 6-10, 7-8, 13-14 & 9.13 & $-$1399.75 \\
 & Team B & 6-10, 7-8 (2), 13-14 & 9.13 & $-$1399.75 \\
 & Team C & 6-10, 7-8 (2), 13-14 & 9.13 & $-$1399.57 \\
 & Team D & 6-10, 7-8 (2), 13-14 & 9.13 & $-$1399.75 \\
 & Team E & n.r. & n.r. & n.r. \\
 & Team F & 6-10, 7-8 (2), 13-14 & 9.13 & $-$1399.57 \\
 & Team G & 6-10, 7-8 (2), 13-14 & 9.13 & $-$1399.57 \\
\bottomrule\end{tabular}\end{table}
\begin{table}[H]\centering\scriptsize\setlength{\tabcolsep}{3pt}
\caption{IEEE RTS-24 with 22 scenarios, Table X of~\citep{garces2009bilevel}.}\label{tab:A10}
\begin{tabular}{l>{\raggedright\arraybackslash}p{5.2cm}rrl}\toprule Source & Plan & Inv.\ (M\euro) & Avg.\ welfare (M\euro) & Formulation \\\midrule
Ref. & 3-9, 6-10, 7-8 (2), 10-11, 11-13, 13-14 & 28.64 & 717.97 & MPEC \\
Team A & 3-9, 6-10, 7-8 (2), 10-11, 11-13, 13-14 & 28.64 & 717.97 & MPEC + SL \\
Team B & 3-9, 6-10, 7-8 (2), 10-11, 11-13, 13-14 & 28.64 & 717.97 & MPEC \\
Team C & 3-9, 6-10, 7-8 (2), 10-11, 11-13, 13-14 & 28.64 & 717.95 & SL \\
Team D & 3-9, 6-10, 7-8 (2), 10-11, 11-13, 13-14 & 28.64 & 717.97 & MPEC + SL \\
Team E & different (incl.\ 1-2 (2), 13-14 (3)) & 29.32 & 518.77 & MPEC \\
Team F & 3-9, 6-10, 7-8 (2), 10-11, 11-13, 13-14 & 28.64 & 718.16 & SL (MPEC 5.8\% gap) \\
Team G & 3-9, 6-10, 7-8 (2), 10-11, 11-13, 13-14 & 28.64 & 718.16 & SL + certificate \\
\bottomrule\end{tabular}\end{table}

\end{document}